\documentclass{article}
\usepackage{spconf,amsmath,graphicx,hyperref}

\usepackage{booktabs,multirow,array,cuted}
\usepackage[table]{xcolor}
\hypersetup{hidelinks}

\newcommand{\ours}{FineCtrl-TTS}
\newcommand{\chl}{ContextualHL}

\title{FINECTRL-TTS: FINE-GRAINED EVALUATION AND CONTROL\\FOR CUSTOMER-SERVICE SPEECH SYNTHESIS}
\name{\begin{tabular}{@{}c@{}}
Yueyi Chen$^{1*}$, Xitong Chen$^{1*}$, Yichen Xu$^{1,2*}$, Kai Chang$^{1,3}$, Yizhou Peng$^{4}$,\\ Changsong Liu$^{4}$,
Eng Siong Chng$^{4}$, Chenyang Lyu$^{1}$, Yuejiao Wang$^{1\dagger}$
\end{tabular}%
\thanks{$^*$Yueyi Chen, Xitong Chen and Yichen Xu contributed equally to this work. $^\dagger$Yuejiao Wang is the corresponding author.}
}

\address{
$^1$Alibaba Group, China \quad $^2$Renmin University of China, China \quad $^3$Tsinghua University, China\\
$^4$Alibaba-NTU Global e-Sustainability CorpLab, Nanyang Technological University, Singapore\\
\{chenyueyi.cyy, chenxitong.cxt, lyuchenyang.lcy, ck544358, wangyuejiao.wyj\}@alibaba-inc.com\\
xu\_yichen@ruc.edu.cn, \{peng.yizhou, changsong.liu, aseschng\}@ntu.edu.sg
}
\begin{document}
\ninept
\maketitle

\begin{abstract}
Customer-service TTS requires natural, speaker-consistent speech, role-appropriate styles, controllable non-verbal events, and realistic dialogue delivery. However, conventional perceptual-quality and speaker-similarity metrics do not directly measure these behaviors. We present \ours{}, a model-agnostic framework that combines utterance-level style and pace instructions with token-aligned non-verbal tags. We further construct FineCustomer, comprising 3,135 structured training pairs and 1,000 held-out evaluation items, and introduce \chl{}, an auditable evaluation protocol that separately assesses style adherence, non-verbal event realization, and dialogue delivery. Our evaluation reveals fine-grained behavioral differences that are not adequately captured by the dimensions and protocols commonly used in prior TTS studies and benchmarks. Fine-tuning experiments on CosyVoice3 show ContextualHL average score boosts from 0.54 to 0.78 and from 0.43 to 0.74 on our FineCustomer-RealWorld and FineCustomer-SeedBench respectively, while conventional scores remain nearly unchanged. Ablations and human evaluation support the effectiveness of our fine-grained control design. Audio samples are available at \url{https://anonymous.4open.science/r/FineCtrl-TTS}.
\end{abstract}

\section{Introduction}
\label{sec:intro}

Neural text-to-speech (TTS) has progressed from autoregressive spectrogram generation~\cite{tacotron2} through parallel acoustic modeling~\cite{fastspeech2} and end-to-end waveform synthesis~\cite{vits} to codec language models with zero-shot cloning and conversational synthesis~\cite{valle,voicebox,naturalspeech2,seedtts,cosyvoice3}. Synthetic speech is now highly natural and speaker-consistent. For AI customer-service agents, however, these qualities alone are insufficient: speech must also convey the intended attitude and suit the agent's communicative role.

Customer-service speech requires control at three granularities. At the dialogue level, each utterance must fit the service scenario and role and sound conversational rather than read aloud. At the utterance level, an agent must adopt an appropriate style and persona, such as speaking calmly but firmly. At the local level, non-verbal events (NV), such as breaths, filled pauses, and laughter, must occur at appropriate positions. Natural, speaker-consistent speech can still fail at any of these levels. We therefore view customer-service TTS as a multi-granularity behavioral-control problem.

Existing TTS systems offer several ways to address these needs. Natural-language instructions specify global speaking attributes~\cite{prompttts,instructtts,parlertts}, while reference speech supports zero-shot voice cloning~\cite{valle,seedtts,cosyvoice3} and prosody or style transfer~\cite{gst,styletts2}. Matching a reference voice does not guarantee the intended persona, while global style control often produces an exaggerated, announcer-like delivery that lacks the warmth and naturalness expected in customer-service conversations. Moreover, utterance-level style and local NV events are often represented separately, leaving their joint control insufficiently specified.

These shortcomings expose a gap in evaluation. Conventional MOS-based tests under ITU-T P.800~\cite{p800} and perceptual-quality predictors such as DNSMOS~\cite{dnsmos}, NISQA~\cite{nisqa}, and UTMOS~\cite{utmos} assess perceptual quality, while speaker-embedding similarities assess identity preservation~\cite{wavlm,unispeechsat}. These measures detect degraded or speaker-inconsistent speech, but do not directly assess instruction adherence, NV placement, or scenario and role appropriateness. 

\begin{figure*}[htbp]
    \centering
    \includegraphics[width=\textwidth]{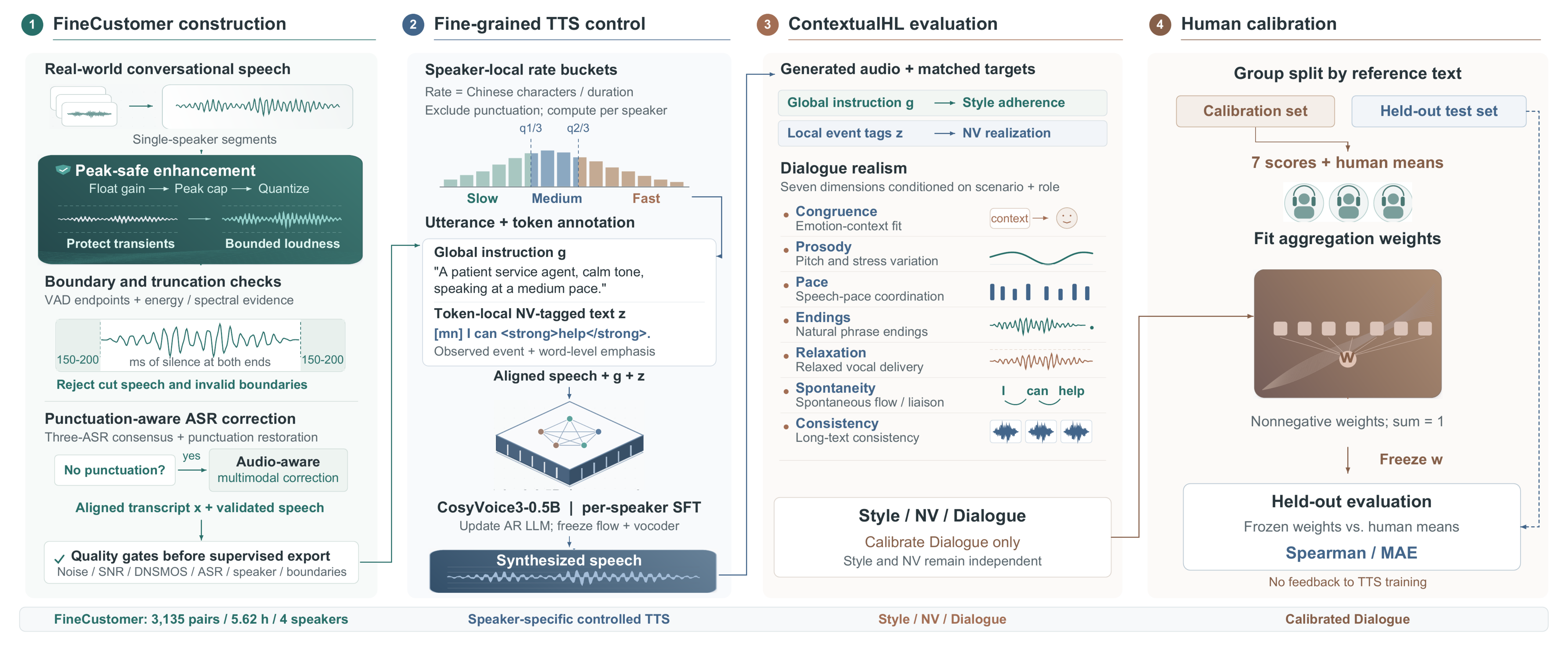}
    \caption{The \ours{} data-to-evaluation workflow. Global instructions encode role, affect, and measured pace; local tags specify NV events inside the text. The evaluation protocol tests the two controls separately and measures their joint effect on dialogue realism.}
    \label{fig:pipeline}
    \vspace{-1em}
\end{figure*}

To address these gaps, we introduce \ours{}, a model-agnostic framework linking behavioral representation with evaluation for customer-service TTS. It encodes service style and speaking rate as utterance-level instructions and marks NV events with token-aligned tags, converting annotated recordings into structured inputs for existing TTS models. A reproducible pipeline yields 3,135 training pairs and 1,000 evaluation prompts from real customer-service speech. Our proposed evaluation protocol, \chl{}, assesses Style, NV, and Dialogue separately, alongside conventional quality and speaker-similarity metrics, to reveal where behavioral control succeeds or fails. Experiments on commercial TTS systems expose behavioral differences missed by conventional metrics, while controlled experiments on CosyVoice3-0.5B showed the effects of FineCtrl-TTS framework, with improved ContextualHL scores for customer-service scenarios.

\section{Method}
\label{sec:method}

As shown in Fig.~\ref{fig:pipeline}, \ours{} integrates quality-controlled data construction, fine-grained prompt TTS, control-aligned evaluation, and human calibration into a unified pipeline. It uses utterance-level instructions for service style and pace, and token-aligned tags for local non-verbal (NV) events. We detail the control representation (Section~\ref{sec:representation}), FineCustomer construction (Section~\ref{sec:data}), and \chl{} (\textit{Contextual Human-Likeness}) evaluation (Section~\ref{sec:contextualhl}).

\subsection{Fine-grained control representation}
\label{sec:representation}

Customer-service behavior operates at both the utterance and the local temporal scale, so we represent each item by a transcript $x$, a global instruction $g$, and an NV-tagged text sequence $z$. The instruction $g$ describes turn-level attributes---service role, speaking style, affect, and speaking pace---whereas $z$ preserves the lexical transcript and inserts explicit marks at the intended locations of NV events such as breaths, filled pauses, laughter, and emphasis.

For a speech-text pair, we first derive a natural-language style description from the recording and its service scenario, describing audible delivery rather than paraphrasing lexical content. As is shown in part 2 of Fig.~\ref{fig:pipeline}, speaking rate is computed as Chinese characters per second, excluding punctuation and whitespace, and labeled slow, moderate, or fast using each speaker's 33rd and 66th percentiles. These speaker-relative labels align with the per-speaker models in Section~\ref{sec:experiments}. These buckets change the conditioning label, not the acoustic target. An audio-grounded NV annotator then inserts event tags into the transcript, producing $z$. Only confidently audible events are annotated at their corresponding transcript positions; discrete events use inline markers such as [mn], while emphasis tags delimit the affected word span. Qwen3.5-Omni-Plus, Gemini 3.1 Pro Preview, and GPT-Audio-1.5 independently generate candidate style description and NV annotations. Human reviewers consolidate the annotations and resolve disagreements by checking the recordings. 

For training, $g$ and $z$ are converted into the target model's input format through an architecture-agnostic interface supporting instruction-following or fine-tunable TTS backbones.

\subsection{FineCustomer and data pipeline}
\label{sec:data}

FineCustomer comprises a curated speech-text corpus for training controllable TTS models and two customer-service evaluation sets, as shown in part 1 of Fig.~\ref{fig:pipeline}. The training corpus is built from production audio by a quality-controlled pipeline: first, loudness normalization applies gain in floating point, caps the resulting peak, and quantizes only afterward to limit gain-induced clipping. After denoising with MossFormer2~\cite{mossformer2}, loudness recovery is bounded by available peak headroom. Speaker diarization then identifies single-speaker regions and excludes segments attributed to background talkers. Same-speaker regions from the target speaker are merged under a 20-second limit and exported at 24 kHz, and voice activity detection independently normalizes silence at both segment edges to 150--200 ms.

Quality gates discard segments failing DNSMOS~\cite{dnsmos}, SNR, or noise checks, or for which three independent ASR systems disagree. Retained hypotheses undergo text correction, speaker and spectral verification, and a boundary audit. 

Each retained recording is annotated as in Section~\ref{sec:representation}, yielding 3,135 speech-text pairs (5.62 hours) from four speakers. FineCustomer also provides two 500-prompt evaluation sets: \textit{FineCustomer-\allowbreak RealWorld} (RealWorld), drawn from in-house data, and \textit{FineCustomer-\allowbreak SeedBench} (SeedBench), derived from the open Chinese Seed-TTS benchmark~\cite{seedtts}. Both are re-annotated using the training schema.

\begin{table*}[htbp]
\caption{Commercial TTS models on the FineCustomer evaluation sets; best per set and mode in bold.}
\label{tab:commercial}
\centering
\scriptsize
\setlength{\tabcolsep}{2.4pt}
\renewcommand{\arraystretch}{1.14}
\begin{tabular*}{\textwidth}{@{\extracolsep{\fill}}llccccc ccc@{}}
\toprule
\multirow{2}{*}{\textbf{Eval. Dataset}} &
\multirow{2}{*}{\textbf{Commercial TTS model}} &
\multicolumn{5}{c}{\textbf{Conventional Metrics}} &
\multicolumn{3}{c}{\textbf{\chl}} \\
\cmidrule(lr){3-7}\cmidrule(l){8-10}
& & DNS & NIS & UTM & SECS & SIM-O & Style & NV & Dialogue \\
\midrule
\rowcolor{black!7}
\multicolumn{10}{c}{\textbf{Instruction-following}} \\
\multirow{2}{*}{\textbf{RealWorld}}
& Qwen-Audio-3.0-TTS-Flash
& $\mathbf{3.39}{\pm}.13$ & $\mathbf{3.90}{\pm}.29$
& $\mathbf{2.85}{\pm}.31$ & $.78{\pm}.05$ & $.88{\pm}.04$
& $.94{\pm}.16$ & -- & $\mathbf{.62}{\pm}.12$ \\
& MiniMax-Speech-2.8-Turbo
& $3.34{\pm}.11$ & $3.39{\pm}.21$ & $2.47{\pm}.31$
& $\mathbf{.82}{\pm}.04$ & $\mathbf{.92}{\pm}.03$
& $\mathbf{.97}{\pm}.13$ & -- & $.61{\pm}.14$ \\
\midrule
\multirow{2}{*}{\textbf{SeedBench}}
& Qwen-Audio-3.0-TTS-Flash
& $3.25{\pm}.15$ & $\mathbf{3.79}{\pm}.38$
& $\mathbf{2.80}{\pm}.33$ & $.77{\pm}.05$ & $.87{\pm}.03$
& $.74{\pm}.27$ & -- & $.56{\pm}.08$ \\
& MiniMax-Speech-2.8-Turbo
& $\mathbf{3.30}{\pm}.13$ & $3.36{\pm}.24$ & $2.45{\pm}.32$
& $\mathbf{.79}{\pm}.04$ & $\mathbf{.90}{\pm}.02$
& $\mathbf{.98}{\pm}.12$ & -- & $\mathbf{.57}{\pm}.08$ \\
\addlinespace[1pt]
\midrule
\rowcolor{black!7}
\multicolumn{10}{c}{\textbf{Zero-shot voice cloning}} \\
\multirow{3}{*}{\textbf{RealWorld}}
& Qwen-Audio-3.0-TTS-Flash
& $3.32{\pm}.14$ & $3.65{\pm}.31$ & $2.71{\pm}.29$
& $.85{\pm}.05$ & $\mathbf{.92}{\pm}.03$
& -- & -- & $\mathbf{.65}{\pm}.17$ \\
& MiniMax-Speech-2.8-Turbo
& $3.37{\pm}.11$ & $3.44{\pm}.21$ & $2.47{\pm}.31$
& $.82{\pm}.04$ & $\mathbf{.92}{\pm}.03$
& -- & -- & $.62{\pm}.15$ \\
& Seed-ICL-2.0
& $\mathbf{3.40}{\pm}.11$ & $\mathbf{3.80}{\pm}.20$
& $\mathbf{2.78}{\pm}.28$ & $\mathbf{.86}{\pm}.05$
& $\mathbf{.92}{\pm}.03$
& -- & -- & $.62{\pm}.14$ \\
\midrule
\multirow{3}{*}{\textbf{SeedBench}}
& Qwen-Audio-3.0-TTS-Flash
& $3.22{\pm}.14$ & $3.55{\pm}.38$
& $2.68{\pm}.30$ & $.81{\pm}.04$ & $.89{\pm}.03$
& -- & -- & $.57{\pm}.10$ \\
& MiniMax-Speech-2.8-Turbo
& $3.31{\pm}.13$ & $3.42{\pm}.24$ & $2.47{\pm}.32$
& $.79{\pm}.04$ & $.89{\pm}.02$
& -- & -- & $.57{\pm}.08$ \\
& Seed-ICL-2.0
& $\mathbf{3.35}{\pm}.11$ & $\mathbf{3.80}{\pm}.21$
& $\mathbf{2.78}{\pm}.27$ & $\mathbf{.82}{\pm}.04$
& $\mathbf{.90}{\pm}.02$
& -- & -- & $\mathbf{.58}{\pm}.09$ \\
\bottomrule
\end{tabular*}
\end{table*}
\vspace{-1.0em}

\subsection{ContextualHL evaluation}
\label{sec:contextualhl}

As shown in part 3 of Fig.~\ref{fig:pipeline}, \chl{} consists of three components, all in $[0,1]$: Style ($S$) scores the delivery of the whole turn against the global instruction $g$, NV ($N$) scores local events against the tagged target $z$, and Dialogue ($D$) scores the realism of the utterance in its service-scenario context; each is conditioned only on the target information relevant to the behavior it evaluates. For $S$, the judge rates overall style, speaking-rate, and emotion match ($s_{\mathrm{sty}}$, $s_{\mathrm{rate}}$, $s_{\mathrm{emo}}$) on a five-point scale, giving $S=(0.50\,s_{\mathrm{sty}}+0.25\,s_{\mathrm{rate}}+0.25\,s_{\mathrm{emo}})/5$; unlike reference-audio style similarity, $S$ is conditioned on a linguistic description of the requested behavior. 

For $N$, we recognize NV events in the generated audio and align them with $z$, scoring realization and localization jointly: with $\mathrm{PCER}$ the phoneme/event-class error rate in percent, $O$ and $I$ the omission and insertion rates, $P$ the position accuracy, and $M$ a five-point naturalness rating, $N=0.4[1-\min(\mathrm{PCER}/100,1)]+0.2(1-O)+0.2(1-I)+0.1P+0.1M/5$, so an event of the wrong type or at the wrong textual location is penalized even if plausible in isolation. The normalized $\mathrm{PCER}$ is capped at $1$, so its contribution is zero for error rates of $100\%$ or higher. 

For $D$, the judge rates emotion--context congruence, prosody variability, speech-pace coordination, ending naturalness, vocal relaxation, spontaneity/liaison, and long-text consistency on a five-point scale, and $D=\sum_k w_k d_k/(5\sum_k w_k)$ over the applicable dimensions $k$. Rather than setting $w_k$ by hand, we fit them by regressing the per-dimension ratings onto the overall human-likeness score of independent human absolute ratings, yielding $0.19$ for the first three dimensions, $0.17$ for ending naturalness, $0.10$ for vocal relaxation, and $0.08$ for the last two. Long-text consistency is inapplicable below 20 Chinese characters, in which case the remaining weights are renormalized.
We implement the protocol with an audio-capable multimodal judge, Qwen3.5-Omni-Plus, which receives the synthesized audio and a component-specific evaluation prompt and returns structured scores under a versioned schema.

\section{Experiments}
\label{sec:experiments}

\subsection{Evaluation setup}
\label{sec:eval_setup}

We conduct experiments on the two FineCustomer evaluation sets described in Section~\ref{sec:data}. RealWorld covers 100 style-only prompts, 100 explicit NV-off controls, 200 single-NV, and 100 multi-NV prompts; every SeedBench prompt carries a style instruction and at least one NV tag. With four speaker references, each set yields 2{,}000 utterances per condition. On RealWorld, Style is scored on the 400 utterances from style-only prompts and NV on the 1{,}600 from prompts with explicit NV targets, including the no-NV controls; SeedBench provides 2{,}000 utterances for every component.

Conventional evaluation reports DNSMOS (DNS)~\cite{dnsmos}, NISQA (NIS)~\cite{nisqa}, UTMOS (UTM)~\cite{utmos}, and---against the speaker reference recording that conditions synthesis---speaker-embedding cosine similarity (SECS)~\cite{wavlm} and SIM-O~\cite{voicebox}; \chl{} reports Style, NV, and Dialogue (Section~\ref{sec:contextualhl}). Higher is always better; DNS, NIS, and UTM are on five-point scales, all other scores lie in $[0,1]$; entries are mean $\pm$ sample standard deviation over evaluated prompts. The judge scores each utterance in one pass at temperature $0.1$ under version-pinned prompt templates whose hashes are stored with every record.

\subsection{Evaluated models}
\label{sec:models}

For commercial APIs we evaluate Qwen-Audio-3.0-TTS-Flash, MiniMax-Speech-2.8-Turbo, and Seed-ICL-2.0~\cite{seedtts}: the first two in both instruction-following and zero-shot voice-cloning modes, Seed-ICL-2.0 only in the latter, as it accepts no style instruction together with cloning. Qwen-Audio-3.0-TTS-Flash takes a free-form customer-service instruction, whereas MiniMax-Speech-2.8-Turbo takes only a categorical emotion/style tag, so all benchmark styles map to calm. The broad calm category accommodates multiple customer-service styles, allowing high Style scores without demonstrating fine-grained style control. None accepts NV-tagged text, and cloning exposes no style control, so those cells of Table~\ref{tab:commercial} read ``--'' and are never imputed.

For controllable training we use CosyVoice3-0.5B~\cite{cosyvoice3}, fine-tuning one model per speaker from a single pretrained checkpoint on that speaker's annotated subset and updating only the autoregressive LLM, with the flow-matching decoder and vocoder frozen.

\subsection{Training settings}
\label{sec:training}

Optimization uses DeepSpeed ZeRO-2 on one GPU, Adam at constant $1{\times}10^{-6}$, dynamic batches up to 2{,}000 frames, gradient clipping at 5, and no gradient accumulation; all conditions share the optimization budget, the epoch-2 checkpoint and, within a comparison, speakers, references, and prompts. \textsc{Base} is ordinary SFT on clean text and speed instructions; \textsc{FineCtrl} trains on the paired $z$ and $g$ of Section~\ref{sec:representation}. At inference, ``--'' is the ordinary prompt, Train-seen style maps each style to its nearest training instruction, and Unseen-style passes the raw style instruction; in Table~\ref{tab:ablation}, \textsc{NV-only} drops style descriptions, \textsc{Inst-only} drops NV tags, \textsc{Full} is \textsc{FineCtrl} with Train-seen inference, and its \textsc{Base} rows repeat those of Table~\ref{tab:main}.

\subsection{Human evaluation}
\label{sec:human_eval}

To check that \chl{} reflects listener perception, we add a blind ranking test: listeners hear \textsc{Base}, \textsc{Base} with the raw Unseen-style instruction, and \textsc{Full} per sampled prompt in randomized order and rank them by customer-service human-likeness. Ten listeners yield 120 and 80 trials; we report the ranked-first rate in Table~\ref{tab:main}. Against \textsc{Base} and \textsc{Base}+Unseen-style, respectively, \textsc{Full} achieves pairwise preference rates of 65.8\% [53.3, 79.2] and 72.5\% [52.5, 87.5] on RealWorld, and 83.8\% [67.5, 97.5] and 77.5\% [58.8, 95.0] on SeedBench (95\% CIs from 10,000 listener/text bootstrap replicates).

\begin{table*}[t]
  \caption{CosyVoice3-0.5B training and inference conditions; Human is the ranked-first rate in a three-way test; best per set in bold.}
  \label{tab:main}
  \centering
  \scriptsize
  \setlength{\tabcolsep}{2.4pt}
  \renewcommand{\arraystretch}{1.14}
  \begin{tabular*}{\textwidth}{@{\extracolsep{\fill}}lllccccc cccc c@{}}
  \toprule
  \multirow{2}{*}{\textbf{Eval. Dataset}} &
  \multirow{2}{*}{\textbf{Training}} &
  \multirow{2}{*}{\textbf{Inference}} &
  \multicolumn{5}{c}{\textbf{Conventional Metrics}} &
  \multicolumn{4}{c}{\textbf{\chl}} &
  \multirow{2}{*}{\textbf{Human}} \\
  \cmidrule(lr){4-8}\cmidrule(l){9-12}
  & & & DNS & NIS & UTM & SECS & SIM-O & Style & NV & Dialogue & Avg. & \\
  \midrule
  \multirow{4}{*}{\textbf{RealWorld}}
  & \textsc{Base} & -- & $3.29{\pm}.20$ & $3.69{\pm}.28$ & $\mathbf{2.60}{\pm}.29$ & $\mathbf{.80}{\pm}.05$ & $\mathbf{.92}{\pm}.02$ &
  $.58{\pm}.24$ & $.46{\pm}.32$ & $.58{\pm}.10$ & $.54$ & $.29$ \\
  & \textsc{Base} & Unseen-style & $\mathbf{3.33}{\pm}.16$ & $\mathbf{3.72}{\pm}.32$ & $2.59{\pm}.34$ & $.77{\pm}.05$ & $.88{\pm}.04$ &
  $\mathbf{.89}{\pm}.20$ & $.47{\pm}.32$ & $.58{\pm}.11$ & $.65$ & $.19$ \\
  & \textsc{FineCtrl} & Train-seen style & $3.32{\pm}.18$ & $3.70{\pm}.27$ & $\mathbf{2.60}{\pm}.30$ & $.79{\pm}.04$ & $.91{\pm}.02$ &
  $.86{\pm}.22$ & $.79{\pm}.28$ & $\mathbf{.69}{\pm}.19$ & $.78$ & $\mathbf{.52}$ \\
  & \textsc{FineCtrl} & Unseen-style & $3.32{\pm}.19$ & $3.70{\pm}.28$ & $2.59{\pm}.31$ & $.79{\pm}.04$ & $.91{\pm}.02$ & $\mathbf{.89}{\pm}.20$ &
  $\mathbf{.80}{\pm}.27$ & $\mathbf{.69}{\pm}.19$ & $\mathbf{.79}$ & -- \\
  \midrule
  \multirow{4}{*}{\textbf{SeedBench}}
  & \textsc{Base} & -- & $3.17{\pm}.22$ & $3.58{\pm}.35$ & $\mathbf{2.60}{\pm}.31$ & $\mathbf{.77}{\pm}.05$ & $\mathbf{.90}{\pm}.02$ &
  $.36{\pm}.15$ & $.41{\pm}.34$ & $.52{\pm}.08$ & $.43$ & $.13$ \\
  & \textsc{Base} & Unseen-style & $\mathbf{3.23}{\pm}.19$ & $\mathbf{3.61}{\pm}.35$ & $2.56{\pm}.38$ & $.74{\pm}.06$ & $.87{\pm}.04$ &
  $\mathbf{.87}{\pm}.20$ & $.43{\pm}.33$ & $.55{\pm}.09$ & $.62$ & $.21$ \\
  & \textsc{FineCtrl} & Train-seen style & $\mathbf{3.23}{\pm}.20$ & $3.60{\pm}.34$ & $2.59{\pm}.33$ & $.76{\pm}.05$ & $\mathbf{.90}{\pm}.03$ &
  $.82{\pm}.25$ & $\mathbf{.75}{\pm}.24$ & $.67{\pm}.19$ & $.74$ & $\mathbf{.66}$ \\
  & \textsc{FineCtrl} & Unseen-style & $3.22{\pm}.20$ & $\mathbf{3.61}{\pm}.34$ & $2.59{\pm}.32$ & $.76{\pm}.05$ & $\mathbf{.90}{\pm}.03$ & $.84{\pm}.23$ &
  $.74{\pm}.24$ & $\mathbf{.68}{\pm}.19$ & $\mathbf{.75}$ & -- \\
  \bottomrule
  \end{tabular*}
  \end{table*}

\begin{table}[htbp]
\centering
\caption{Ablation of the two \ours{} supervision channels; best per evaluation set in bold.}
\label{tab:ablation}
\scriptsize
\setlength{\tabcolsep}{3pt}
\renewcommand{\arraystretch}{1.14}
\begin{tabular*}{\columnwidth}{@{\extracolsep{\fill}}llcccc@{}}
\toprule
\multirow{2}{*}{\textbf{Eval. Dataset}} &
\multirow{2}{*}{\textbf{Condition}} &
\multicolumn{4}{c}{\textbf{\chl}} \\
\cmidrule(lr){3-6}
& & \textbf{Style} & \textbf{NV} & \textbf{Dialogue} & \textbf{Avg.} \\
\midrule
\multirow{4}{*}{\textbf{RealWorld}}
& \textsc{Base} & $.58{\pm}.24$ & $.46{\pm}.32$ & $.58{\pm}.10$ & $.54$ \\
& \textsc{NV-only} & $.73{\pm}.26$ & $\mathbf{.79}{\pm}.28$ & $\mathbf{.69}{\pm}.18$ & $.73$ \\
& \textsc{Inst-only} & $\mathbf{.89}{\pm}.20$ & $.47{\pm}.32$ & $.59{\pm}.12$ & $.65$ \\
& \textsc{Full} & $.86{\pm}.22$ & $\mathbf{.79}{\pm}.28$ & $\mathbf{.69}{\pm}.19$ & $\mathbf{.78}$ \\
\midrule
\multirow{4}{*}{\textbf{SeedBench}}
& \textsc{Base} & $.36{\pm}.15$ & $.41{\pm}.34$ & $.52{\pm}.08$ & $.43$ \\
& \textsc{NV-only} & $.44{\pm}.15$ & $.74{\pm}.24$ & $.63{\pm}.19$ & $.60$ \\
& \textsc{Inst-only} & $\mathbf{.83}{\pm}.23$ & $.41{\pm}.33$ & $.54{\pm}.09$ & $.60$ \\
& \textsc{Full} & $.82{\pm}.25$ & $\mathbf{.75}{\pm}.24$ & $\mathbf{.67}{\pm}.19$ & $\mathbf{.74}$ \\
\bottomrule
\end{tabular*}
\end{table}

\section{Results and discussion}
\label{sec:results}

\subsection{Commercial TTS model evaluation}
\label{sec:commercial}

Table~\ref{tab:commercial} evaluates three deployed commercial systems on both FineCustomer sets using the synthesis modes supported by their interfaces. The results show that conventional metrics provide limited evidence about customer-service suitability. In instruction-following mode on SeedBench, Qwen-Audio-3.0-TTS-Flash and MiniMax-Speech-2.8-Turbo differ by only $0.05$ in DNS and $0.03$ in SIM-O, making their suitability difficult to distinguish from conventional scores alone. Moreover, rankings differ across perceptual-quality and behavioral dimensions: Qwen-Audio-3.0-TTS-Flash leads MiniMax-Speech-2.8-Turbo by $0.43$ in NIS and $0.35$ in UTM, but obtains a lower Style score ($0.74$ versus $0.98$); in zero-shot voice-cloning mode on RealWorld, Seed-ICL-2.0 achieves the best scores on all five conventional metrics, yet trails Qwen-Audio-3.0-TTS-Flash in Dialogue ($0.62$ versus $0.65$). Conventional scores therefore do not by themselves indicate whether the requested style is realized or whether an utterance fits its service role.

\subsection{Fine-grained SFT}
Table~\ref{tab:main} crosses the two training recipes with inference prompts of increasing specificity on a shared backbone, speaker set, and evaluation set, so the comparison isolates the effects of the training representation or of the inference instruction. The conventional block stays nearly flat: across the four RealWorld rows, DNS, NIS, UTM, SECS, and SIM-O each span $\le 0.04$, whereas Style spans $0.31$, NV $0.34$, and Dialogue $0.11$, and Style spans $0.51$ on SeedBench. \chl{} therefore resolves conditions that conventional scores leave tied.

Training, not prompting, is decisive. \textsc{FineCtrl} raises Contextual Avg.\ from $0.54$ to $0.78$ and from $0.43$ to $0.74$, every component gaining at least $0.11$, whereas the raw Unseen-style prompt on \textsc{Base} lifts Style alone ($0.31$ and $0.51$) and moves NV and Dialogue by at most $0.03$: prompts make global delivery legible, but localized events and dialogue realism need training-time control. Listeners agree, ranking \textsc{FineCtrl} first in $0.52$ and $0.66$ of trials against at most $0.30$ for either \textsc{Base} setting. 

\subsection{Training ablation}

Table~\ref{tab:ablation} isolates the contributions of the global instruction and local NV-tag supervision by removing one channel at a time from \textsc{Full}. The two channels primarily affect their intended dimensions: \textsc{NV-only} raises NV from $0.46$ to $0.79$ on RealWorld and from $0.41$ to $0.74$ on SeedBench, whereas \textsc{Inst-only} raises Style to $0.89$ and $0.83$ while leaving NV within $0.01$ of \textsc{Base}. This channel-specific response supports the intended division between global delivery style and localized event realization.

Dialogue also improves more with NV supervision than with instruction-only training, increasing from $0.58$ to $0.69$ on RealWorld and from $0.52$ to $0.63$ on SeedBench under \textsc{NV-only}, but by at most $0.02$ under \textsc{Inst-only}. This pattern suggests that local event supervision contributes more directly to dialogue-turn realism than global style conditioning.

Combining both channels gives the strongest overall contextual behavior. \textsc{Full} achieves the highest NV and Contextual Avg. scores on both evaluation sets, reaching $0.79/0.75$ for NV and $0.78/0.74$ for Contextual Avg., compared with $0.54/0.43$ for \textsc{Base}. Meanwhile, the conventional metrics remain nearly unchanged, indicating that the observed gains primarily reflect improved controllability rather than general acoustic quality.

\section{Conclusion}
\label{sec:conclusion}

We present \ours{}, a customer-service-oriented framework combining production audio cleaning, fine-grained annotation, controllable TTS training, and \chl{} evaluation. Commercial results show that conventional metrics do not adequately capture style adherence or dialogue behavior, while controlled CosyVoice3-0.5B experiments yield substantial gains in Style, NV, and Dialogue with nearly unchanged conventional scores. Ablations reveal that global instructions govern role and delivery, whereas local tags improve NV realization and dialogue realism. A blind three-way ranking test with ten listeners prefers \textsc{Full} on both evaluation sets, supporting \chl{} in identifying the best system among the three tested conditions. Overall, \ours{} offers a traceable way to measure customer-service behaviors that scalar naturalness metrics leave unobserved.

\clearpage

\bibliographystyle{IEEEbib}
\bibliography{reference}

@inproceedings{tacotron2,
  author    = {Shen, Jonathan and Pang, Ruoming and Weiss, Ron J. and Schuster, Mike and Jaitly, Navdeep and Yang, Zongheng and Chen, Zhifeng and Zhang, Yu and Wang, Yuxuan and Skerry-Ryan, R. J. and Saurous, Rif A. and Agiomyrgianakis, Yannis and Wu, Yong},
  title     = {Natural {TTS} Synthesis by Conditioning {WaveNet} on Mel Spectrogram Predictions},
  booktitle = {Proceedings of the IEEE International Conference on Acoustics, Speech and Signal Processing (ICASSP)},
  pages     = {4779--4783},
  year      = {2018}
}

@inproceedings{fastspeech2,
  author    = {Ren, Yi and Hu, Chenxu and Tan, Xu and Qin, Tao and Zhao, Sheng and Zhao, Zhou and Liu, Tie-Yan},
  title     = {{FastSpeech 2}: Fast and High-Quality End-to-End Text to Speech},
  booktitle = {International Conference on Learning Representations (ICLR)},
  year      = {2021}
}

@inproceedings{vits,
  author    = {Kim, Jaehyeon and Kong, Jungil and Son, Juhee},
  title     = {Conditional Variational Autoencoder with Adversarial Learning for End-to-End Text-to-Speech},
  booktitle = {Proceedings of the 38th International Conference on Machine Learning (ICML)},
  pages     = {5530--5540},
  year      = {2021}
}

@article{valle,
  author  = {Wang, Chengyi and Chen, Sanyuan and Wu, Yu and Zhang, Ziqiang and Zhou, Long and Liu, Shujie and Chen, Zhuo and Liu, Yanqing and Wang, Huaming and Li, Jinyu and He, Lei and Zhao, Sheng and Wei, Furu},
  title   = {Neural Codec Language Models are Zero-Shot Text to Speech Synthesizers},
  journal = {arXiv preprint arXiv:2301.02111},
  year    = {2023}
}

@inproceedings{voicebox,
  author    = {Le, Matthew and Vyas, Apoorv and Shi, Bowen and Karrer, Brian and Sari, Leda and Moritz, Rashel and Williamson, Mary and Manohar, Vimal and Adi, Yossi and Mahadeokar, Jay and Hsu, Wei-Ning},
  title     = {Voicebox: Text-Guided Multilingual Universal Speech Generation at Scale},
  booktitle = {Advances in Neural Information Processing Systems},
  volume    = {36},
  year      = {2023}
}

@inproceedings{naturalspeech2,
  author    = {Shen, Kai and Ju, Zeqian and Tan, Xu and Liu, Yanqing and Leng, Yichong and He, Lei and Qin, Tao and Zhao, Sheng and Bian, Jiang},
  title     = {{NaturalSpeech 2}: Latent Diffusion Models are Natural and Zero-Shot Speech and Singing Synthesizers},
  booktitle = {International Conference on Learning Representations (ICLR)},
  year      = {2024}
}

@article{seedtts,
  author  = {Anastassiou, Philip and Chen, Jiawei and Chen, Jitong and Chen, Yuanzhe and Chen, Zhuo and others},
  title   = {{Seed-TTS}: A Family of High-Quality Versatile Speech Generation Models},
  journal = {arXiv preprint arXiv:2406.02430},
  year    = {2024}
}

@article{cosyvoice3,
  author  = {Du, Zhihao and Wang, Yuxuan and Chen, Qian and Zhang, Xian and others},
  title   = {{CosyVoice 3}: Towards In-the-Wild Speech Generation via Scaling-Up and Post-Training},
  journal = {arXiv preprint},
  year    = {2025}
}

@techreport{p800,
  author      = {{ITU-T}},
  title       = {Methods for Subjective Determination of Transmission Quality},
  institution = {International Telecommunication Union},
  year        = {1996}
}

@inproceedings{dnsmos,
  author    = {Reddy, Chandan K. A. and Gopal, Vishak and Cutler, Ross},
  title     = {{DNSMOS}: A Non-Intrusive Perceptual Objective Speech Quality Metric to Evaluate Noise Suppressors},
  booktitle = {Proceedings of the IEEE International Conference on Acoustics, Speech and Signal Processing (ICASSP)},
  pages     = {6493--6497},
  year      = {2021},
  doi       = {10.1109/ICASSP39728.2021.9414878}
}

@inproceedings{nisqa,
  author    = {Mittag, Gabriel and Naderi, Babak and Chehadi, Assmaa and Moller, Sebastian},
  title     = {{NISQA}: A Deep {CNN}-Self-Attention Model for Multidimensional Speech Quality Prediction with Crowdsourced Datasets},
  booktitle = {Proceedings of Interspeech},
  pages     = {2127--2131},
  year      = {2021},
  doi       = {10.21437/Interspeech.2021-2046}
}

@inproceedings{utmos,
  author    = {Saeki, Takaaki and Xin, Detai and Nakata, Wataru and Koriyama, Tomoki and Takamichi, Shinnosuke and Saruwatari, Hiroshi},
  title     = {{UTMOS}: {UTokyo-SaruLab} System for {VoiceMOS} Challenge 2022},
  booktitle = {Proceedings of Interspeech},
  pages     = {4521--4525},
  year      = {2022},
  doi       = {10.21437/Interspeech.2022-439}
}

@article{wavlm,
  author    = {Chen, Sanyuan and Wang, Chengyi and Chen, Zhengyang and Wu, Yu and Liu, Shujie and Chen, Zhuo and Li, Jinyu and Kanda, Naoyuki and Yoshioka, Takuya and Xiao, Xiong and Wu, Jian and Zhou, Long and Ren, Shuo and Qian, Yanmin and Qian, Yao and Zeng, Michael and Yu, Xiangzhan and Wei, Furu},
  title     = {{WavLM}: Large-Scale Self-Supervised Pre-Training for Full Stack Speech Processing},
  journal   = {IEEE Journal of Selected Topics in Signal Processing},
  volume    = {16},
  number    = {6},
  pages     = {1505--1518},
  year      = {2022},
  doi       = {10.1109/JSTSP.2022.3188113}
}

@inproceedings{unispeechsat,
  author    = {Chen, Sanyuan and Wu, Yu and Wang, Chengyi and Chen, Zhengyang and Chen, Zhuo and Liu, Shujie and Wu, Jian and Qian, Yanmin and Wei, Furu and Li, Jinyu and Yu, Xiangzhan},
  title     = {{UniSpeech-SAT}: Universal Speech Representation Learning with Speaker Aware Pre-Training},
  booktitle = {Proceedings of the IEEE International Conference on Acoustics, Speech and Signal Processing (ICASSP)},
  pages     = {6152--6156},
  year      = {2022}
}

@inproceedings{prompttts,
  author    = {Guo, Zhifang and Leng, Yichong and Wu, Yihan and Zhao, Sheng and Tan, Xu},
  title     = {{PromptTTS}: Controllable Text-to-Speech with Text Descriptions},
  booktitle = {Proceedings of the IEEE International Conference on Acoustics, Speech and Signal Processing (ICASSP)},
  pages     = {1--5},
  year      = {2023}
}

@article{instructtts,
  author  = {Yang, Dongchao and Liu, Songxiang and Huang, Rongjie and Lei, Jinchuan and Weng, Chao and Meng, Helen and Yu, Dong},
  title   = {{InstructTTS}: Modelling Expressive {TTS} in Discrete Latent Space with Natural Language Style Prompt},
  journal = {IEEE/ACM Transactions on Audio, Speech, and Language Processing},
  year    = {2024}
}

@article{parlertts,
  author  = {Lyth, Dan and King, Simon},
  title   = {Natural Language Guidance of High-Fidelity Text-to-Speech with Synthetic Annotations},
  journal = {arXiv preprint arXiv:2402.01912},
  year    = {2024}
}

@inproceedings{gst,
  author    = {Wang, Yuxuan and Stanton, Daisy and Zhang, Yu and Skerry-Ryan, R. J. and Battenberg, Eric and Shor, Joel and Xiao, Ying and Ren, Fei and Jia, Ye and Saurous, Rif A.},
  title     = {Style Tokens: Unsupervised Style Modeling, Control and Transfer in End-to-End Speech Synthesis},
  booktitle = {Proceedings of the 35th International Conference on Machine Learning (ICML)},
  pages     = {5180--5189},
  year      = {2018}
}

@inproceedings{styletts2,
  author    = {Li, Yinghao Aaron and Han, Cong and Raghavan, Vinay and Mischler, Gavin and Mesgarani, Nima},
  title     = {{StyleTTS 2}: Towards Human-Level Text-to-Speech through Style Diffusion and Adversarial Training with Large Speech Language Models},
  booktitle = {Advances in Neural Information Processing Systems},
  volume    = {36},
  year      = {2023}
}

@inproceedings{mossformer2,
  author    = {Zhao, Shengkui and Ma, Bin and Watcharasupat, Karn N. and Ni, Zhijie and Zhang, Chong and Wang, Hao and Nguyen, Trung Hieu and Zhou, Jie and Ma, Xiongwei and Li, Eng Siong},
  title     = {{MossFormer2}: Combining Transformer and {RNN}-Free Recurrent Network for Enhanced Time-Domain Monaural Speech Separation},
  booktitle = {Proceedings of the IEEE International Conference on Acoustics, Speech and Signal Processing (ICASSP)},
  year      = {2024}
}

\end{document}